\documentclass[10pt,conference]{IEEEtran}\IEEEoverridecommandlockouts
\usepackage{latexsym}\usepackage{graphicx}
\newcommand{\psfx}[2]{\includegraphics[width=#2]{#1}}
\newcommand{\citen}[1]{\citenum[#1]}
\newcommand{\bfu}{\mbox{\boldmath $u$}}\newcommand{\bfx}{\mbox{\boldmath $x$}}

\newcommand{\bfe}{\mbox{\boldmath $e$}}\newcommand{\bfnul}{\mbox{\boldmath $0$}}
\newcommand{\bfa}{\mbox{\boldmath $a$}}\newcommand{\bfone}{\mbox{\boldmath $1$}}
\newcommand{\bfy}{\mbox{\boldmath $y$}}\newcommand{\bfv}{\mbox{\boldmath $v$}}
\newcommand{\bfc}{\mbox{\boldmath $c$}}\newcommand{\bfw}{\mbox{\boldmath $w$}}

\newcommand{\bfr}{\mbox{\boldmath $r$}}

\newcommand{\beq}{\begin{equation}}\newcommand{\eeq}{\end{equation}}
\newtheorem{theorem}{Theorem}
\newtheorem{exam}{{\bf Example}}\newenvironment{example}{\begin{exam} \rm }{\normalsize \end{exam}}
\usepackage{cite} \usepackage{amssymb}\usepackage{amsmath}

\def\endofproof{\hfill\rule{6pt}{6pt}}
\usepackage{xcolor}

\begin{document}
\title{Constructions of low-complexity concatenated $q$-ary constant-composition codes
\thanks{Kees A. Schouhamer Immink is with Turing Machines Inc, Willemskade 15, 3016 DK Rotterdam, The Netherlands. E-mail: immink@turing-machines.com.}
\thanks{Jos H. Weber is with Delft University of Technology, 2628 CD Delft, The Netherlands. E-mail: j.h.weber@tudelft.nl. }
\thanks{Tuan Thanh Nguyen, Yeow Meng Chee, and Kui Cai are with the Science, Mathematics and Technology Cluster, Singapore University of Technology and Design, 8 Somapah Rd, 487372, Singapore. E-mail: \{tuanThanh\_nguyen, ymchee, cai\_kui\}@sutd.edu.sg.}
\thanks{This work was supported by the Singapore Ministry of Education Academic Research Fund Tier 2 T2EP50221-0036 and SUTD Kickstarter Initiative (SKI) Grant  2021\_04\_05.}
}
\author{Kees A. Schouhamer Immink, Jos H. Weber, Tuan Thanh Nguyen, Yeow Meng Chee, and Kui Cai}
\maketitle
\begin{abstract} We investigate an encoding method that maps binary source data to $q$-ary codewords with a prescribed composition using a small number of look-up tables (LUTs). We present a general method for constructing weight matrices that satisfy global composition constraints while maximizing entropy. The framework is extended to concatenated constrained coding, enabling improved throughput and flexible trade-offs between efficiency and implementation complexity. Analytical expressions for coding redundancy and throughput are derived to characterize these trade-offs. Implementation examples of large $q$-ary code are presented.\end{abstract}
\par 
\textbf{\textit{Keywords$-$}}balanced code, concatenated constrained code, constant-composition code, constant-weight code, constrained code, Knuth's algorithm, $m$-out-of-$n$ code, Round-Robin algorithm, weight matrix.

\section{Introduction}  
Let $\bfx=(x_1, x_2, \ldots, x_n)$, $x_i \in \Sigma_q =\{1,2, \ldots, q\}$, $q \geq 2$, be an $n$-symbol codeword. The \emph{composition} or \emph{weight} vector (we use the terms interchangeably) of $\bfx$ is denoted by the vector $\bfw(\bfx)=[w_1, \ldots, w_q]$, where $w_j$ represents the number of occurrences of the symbol $j$ in $\bfx$. In other words, 
\beq  w_j= |\{i:1 \le i \le n,\ x_i=j\}|, \quad  1\leq j \leq q, \eeq
where $|X|$ denotes the cardinality of the set $X$. Clearly, $\sum_{j=1}^q w_j=n$. In a \emph{constant-composition code} (in short, CCC) each codeword has the same composition vector~[\citen{Chu},~\citen{T13}]. Constant-composition codes specialize to \emph{constant-weight codes} in the binary case, $q=2$, \emph{symbol permutation invariant} balanced (SPI-balanced) codes~[\citen{M12},~\citen{M16}] or \emph{symbol balanced} (SB) codes~\cite{W11} if all $q$ symbols appear equally often in any codeword of length $n$, thus $w_i=\frac{n}{q}$. In the case where each symbol occurs exactly once (i.e., $q=n$), the resulting codes are referred to as \emph{permutation codes}~[\citen{Pav},~\citen{Fe7},~\citen{Bl9},~\citen{Sle}].  

Constant-composition codes have been widely adopted in data storage systems~[\citen{I89},~\citen{Alb}], code-division multiple-access (CDMA) for optical communications~\cite{Ch8}, composition distribution mapping~[\citen{Boc},~\citen{Sc4},~\citen{Civ},~\citen{Feh},~\citen{Yo3}], frequency hopping sequences~\cite{Fuj}, power line communications~[\citen{Pav},~\citen{C16}], test pattern generation for circuit testing~\cite{T16}, identification coding~\cite{Gun}, and VLSI design~[\citen{T15},~\citen{Sk1}]. Efficiently designed constant-composition codes may help to mitigate write errors in flash memories~[\citen{Jia},~\citen{Li7}] and in DNA-based storage systems~[\citen{Si8},~\citen{Gup}]. 

An important application arises in channel mismatch scenarios~\cite{I73}, where, for example, the exact value of the amplitude and/or offset (translation) of the received signal is unknown and time-varying. Slepian~\cite{Sle} showed that the error performance of optimal detection of codewords taken from a constant-composition code is immune to gain and offset mismatch.  

Various methods have been proposed for constructing $q$-ary constant-composition codes. Knuth~\cite{Knu}, for example,  introduced a seminal algorithm for translating binary source words into {\it balanced} binary codewords, each containing an equal number of 0s and 1s. Immink {\it et al.}~\cite{I91} presented constructions of very long binary constant-weight codewords with significantly reduced complexity by a class of constrained codes, referred to as {\it concatenated constrained codes}. Mascella and Tallini~\cite{M12},~\cite{M16}, as well as Weber \emph{et al.}~\cite{W11}, developed algorithms for converting $q$-ary source sequences into symbol-balanced $q$-ary sequences, in which each of the $q$ symbols occurs with equal frequency. A ternary variable-to-fixed length balancing scheme was presented in~\cite{Rap}. Cover~\cite{Cov} and Schalkwijk~\cite{Sch} (Pascal triangle method) proposed enumerative encoding and decoding schemes for binary to binary constant-composition codes. Encoding methods for $(d,\,k)$ binary runlength limited (RLL) codes have been based on binary to $(k-d+1)$-ary constant-composition codes~[\citen{Mi6},~\citen{Dat}].

While enumerative algorithms of $q$-ary constant-composition codes are capacity-achieving, they rely on the computation of multinomial coefficients, leading to either time complexity for on-the-fly computation or space complexity when precomputed and stored in look-up tables~[\citen{Mi6},~\citen{Dat}]. The size of the look-up tables scales on the order of $n^3$~[\citen{Kur},~\citen{But}], which can be prohibitive in practical scenarios. Consequently, alternative code constructions and implementation strategies warrant further investigation.

This work builds on the binary case, $q=2$, presented in~\cite{I91}, and investigates methods for translating binary source data into $q$-ary, $q>2$, long constant-composition codewords. Our approach sacrifices optimal capacity, creating a trade-off between implementation simplicity versus coding efficiency. The framework is extended to multi-layer constrained coding~\cite{I91}, enabling improved throughput and flexible trade-offs between efficiency and implementation complexity.

{\bf Paper structure:} Section~\ref{duallayer} introduces some fundamental properties of constant-composition codes. Sections~\ref{secbasic} and~\ref{secbasiccon} present a basic coding approach for generating codewords with a prescribed weight vector using a small number of look-up tables. In Section~\ref{seccccc}, we introduce concatenated $q$-ary constant-composition codes. In Section~\ref{secduallayer} we describe and analyze a general method for designing concatenated $q$-ary constant-composition codes. In Section~\ref{secexamples}, we present examples of large $q$-ary code implementations. Finally, Section~\ref{secconclusions} concludes the paper.
\section{Constant-composition code, definitions}\label{duallayer}
We start with some definitions and properties of $q$-ary constant-composition codes. 

Let $\bfx=(x_1,\ldots,x_n)$, $x_i\in \Sigma_q=\{1,2,\ldots,q\}$, be a $q$-ary word of length $n$. A constant-composition code, denoted by ${\cal S}(\bfw,n)$, defined as 
\beq {\cal S}(\bfw,n)=\left\{\bfx \in \Sigma_q^n: \bfw(\bfx)=\bfw\right\},\eeq
consists of all $q$-ary words of length $n$ with composition vector $\bfw=[w_1, \ldots, w_q]$, $w_i>0$, $i\in\Sigma_q$. 
(Note that if $w_j=0$, then symbol $j$ never occurs in any codeword. The effective alphabet therefore contains fewer than $q$ symbols.) The size of ${\cal S}(\bfw,n)$, denoted by $|{\cal S}(\bfw,n)|$, is given by the multinomial coefficient 
\beq |{\cal S}(\bfw, n)| = \frac{n!}{w_1! w_2! \ldots w_{q}!} \label{eqmultinom}.\eeq
The code's \emph{capacity}, denoted by $C(\bfw,n)$ is defined as
\beq C(\bfw, n)=\log_2|{\cal S}(\bfw,n)|. \label{eqcap12}  \eeq
The set of composition vectors $\bfw=[w_1, \ldots, w_q]$, $w_i \in \{0,1, \ldots, n\}$, denoted by $Q_q(n)$, is defined as
\beq Q_q(n) = \left \{\bfw \in \Sigma_n^{q}: \sum_{i=1}^q w_i=n  \right\}. \eeq
The number of distinct composition vectors, which is equal to the number of compositions of the integer $n$ into $q$ non-negative integers, can be found with the \emph{balls and bars} argument~\cite{Fla}, so that,
\beq |Q_q(n)| = {{n+q-1} \choose{q-1}}. \eeq 
\section{Basic approach}\label{secbasic}
We describe a basic approach for generating codewords $\bfy$ of length $n$ over a $q$-ary alphabet with prescribed composition vector $\bfw$. The composition vector $\bfw \in Q_q(n)$, is called the \emph{target weight distribution} or \emph{weight vector}. Since $n$ may be too large for direct translation, the $n$-symbol codeword $\bfy$ is partitioned into $k$ subwords, $\bfy_i$, $1 \leq i \leq k$, of equal length $m$, so that $n=km$ and $\bfy=(\bfy_1, \bfy_2,\ldots,\bfy_k)$.
\subsection{Introduction and definitions}
Using at most $k$ look-up tables (LUTs), an encoder translates source data into the $k$ $m$-symbol subwords $\bfy_i$, where $\bfy_i \in {\cal S}(\bfw_i,m)$, $1 \leq i \leq k$ and $\bfw_i \in Q_q(m)$. To that end, we define the bijective mapping $f_{\bfw_i}:\{0,1\}^{\nu_i} \rightarrow {\cal S}(\bfw_i,m)$ of $\nu_i=\lfloor \log_2 |{\cal S}(\bfw_i,m)|\rfloor$ source bits to an $m$-symbol subword of composition $\bfw_i$, where it is assumed that elements in ${\cal S}(\bfw_i,m)$ are removed until the set's cardinality equals $2^{\nu_i}$. As a result, a total of a fixed $\sum_{i=1}^k\nu_i$ source bits can be encoded in $\bfy$. Note that in the main exposition, we compute the `ideal', unpruned, size of the various sets. In the worked examples~\ref{exW1} and~\ref{exW2}, we show the detrimental effect of such set truncations. 

Clearly, $\bfy \in {\cal S}(\bfw,n)$ if the subword weights satisfy 
\beq \bfw = \sum_{i=1}^k \bfw_i .\label{eqbfw12} \eeq 
In order to construct a collection of $k$ weight vectors that satisfies (\ref{eqbfw12}), it is convenient to introduce a $k \times q$ weight matrix, denoted by $W$, with non-negative integer elements. To that end, let
\beq W = \left[\begin{array}{c} \bfw_1\\ \bfw_2\\ \vdots\\ \bfw_k \end{array}\right], \label{eqvibfw35} \eeq
where each row, $\bfw_i$, is an element of $Q_q(m)$. The $j$th element of the weight vector, $\bfw_i$, is denoted by $W_{i,j}$, $1\leq j\leq q$, i.e., $W_{i,j}$ represents the number of times the symbol $j$ occurs in the $i$th subword. The matrix $W$ is said to be \emph{valid} if the rows $\bfw_i \in Q_q(m)$, $1 \leq i \leq k$, and the column-sums satisfy $\sum_{i=1}^k W_{i,j}=w_j$, $1 \leq j \leq q$. 

The number of available codewords, denoted by $V_0$, is given by
\beq V_0 = \prod_{i=1}^k |{\cal S}(\bfw_i,m)| . \label{eqV0a}\eeq 
The throughput or \emph{entropy} of $W$, denoted by $T_0$, is defined as
\beq  T_0 = \log_2 V_0 = \sum_{i=1}^k\log_2|{\cal S}(\bfw_i,m)|, \label{eqV0b} \eeq 
or alternatively 
\beq T_0 = k\log_2 (m!)-\sum_{i=1}^k \sum_{j=1}^q \log_2 (W_{i,j}!),\eeq 
which is obtained from (\ref{eqV0b}) by substituting the multinomial coefficient expressions defined in (\ref{eqmultinom}). 
\subsection{Constructing the matrix $W$}
Each row sum of $W$ equals $m$ and the sum of the $j$th column equals $w_j$. The enumeration of matrices of non-negative integers with prescribed row and column sums have been studied in the literature~[\citen{St7},~\citen{Bar}]. Our objective, however, is different: given the row sums, $m$, column sums, $w_j$, and the parameters $k$ and $q$, we aim to construct a matrix $W$ that satisfies these constraints. When multiple valid matrices exist, we select the one that maximizes the throughput. A valid matrix, $W$, that maximizes the throughput, $T_0$, is referred to as \emph{maxentropic}. 

The algorithm described below is a simple greedy procedure for constructing a valid, not necessarily maxentropic, weight matrix $W$.\\[0.5ex]
{\bf Algorithm 1:}\\
{\color{blue} Input:} alphabet $q$, subword length $m$, number of subwords $k$, and target composition vector $\bfw \in Q_q(km)$.\\
{\color{blue} Initialize} $k \times q$ zero matrix $W$,\\ $r_i=m$, $1 \leq i\leq k$, and $w'_j=w_j$, $1 \leq j \leq q$.\\
{\color{blue} For} $i=1$ {\color{blue} to} $k$: {\color{blue} for} $j=1$ {\color{blue} to} $q$: \\  
{\color{blue} Set} $a=\min(r_i, w'_j)$;$W_{i,j}\leftarrow a;$ $w'_j\leftarrow w'_j-a;$ $r_i \leftarrow r_i-a$.\\
{\color{blue} Output.} $W$\endofproof\\[2ex]
{\bf Proof:} At initialization, we have \[\sum_{i=1}^k r_i = \sum_{j=1}^q w'_j = k \times m.\]
At each step of the algorithm, we assign $a=\min(r_i,w'_j)$, and update $r_i\leftarrow r_i-a$, $w'_j\leftarrow w'_j-a$. Since $a\ge 0$ and $a\le r_i,w'_j$, all elements of $W$, $\bfr$, and $\bfw'$ remain non-negative integers throughout. Each update maintains the equality $\sum_{i=1}^k r_i=\sum_{j=1}^q w'_j$.

We next show that each row $i$ is completely filled, i.e., $r_i=0$ at the end of the inner loop. Suppose, for contradiction, that after processing all columns $j=1,\ldots,q$, we have $r_i > 0$. Then, clearly, $w'_j=0$ for all $j$, since otherwise $a=\min(r_i,w'_j)>0$ would further reduce $r_i$. This implies $\sum_{j=1}^q w'_j = 0$, and hence, by the invariant, $\sum_{i=1}^k r_i = 0$, which contradicts $r_i>0$. Therefore, each row must satisfy $r_i=0$ after processing all columns.

Finally, when the algorithm terminates, all $r_i=0$ and all $w'_j=0$, so the constructed matrix $W$ has row sums equal to $m$ and column sums equal to $w_j$. Hence, $W$ is a valid weight matrix.\endofproof\\[1ex]
\begin{example} Let $q = 4$, $m = 4$, $k = 4$, $\bfw=[7,2,2,5] \in Q_4(16)$; $n = km=16$. Capacity equals $C(\bfw,n)= 23.04$ from (\ref{eqcap12}). With Algorithm~1 we obtain 
\beq W=\left[\begin{array}{cccc}4& 0& 0& 0\\3& 1& 0& 0\\ 0& 1& 2& 1\\0& 0& 0& 4\\\end{array}\right]. \eeq
We obtain $V_0=4\times 12=48$, so that the throughput efficiency relative to the capacity, denoted by $\eta$, equals $\eta=\log_2(V_0)/C(\bfw,n)=0.24$. With an exhaustive search, generating all valid matrices $W$, and selecting $W'$ that maximizes $V_0$,  we obtain
\beq W'=\left[\begin{array}{cccc} 1& 0& 1& 2\\ 2& 0& 1& 1\\ 2& 1& 0& 1\\2& 1& 0& 1\\\end{array}\right]. \eeq
In this case, we find $V'_0=12^4=20736$, so that $\eta'=0.62$: a significant improvement with respect to $\eta=0.24$ based on $W$ found by the greedy algorithm. 

Observe that the matrix $W'$ has nearly `flat' columns. By its nature, the greedy algorithm concentrates large numbers of symbols in a small number of array positions, which reduces the code's throughput.\endofproof\\[0.5ex]\end{example}

The next theorem shows that 'flat' columns maximize the throughput. 
\begin{theorem} \label{theomaxW} \emph{Suppose that $W$ is a $k \times q$ weight matrix that maximizes the throughput. 
For any symbol $j$, $1 \le j \le q$, and for any two row indices $i_1$ and $i_2$, where $1 \le i_1, i_2 \le k$, we must have}
\beq |W_{i_1,j} - W_{i_2,j}| \le 1.\eeq
In other words, each of the $k$ subwords contributes to the weight of symbol $j$ as evenly as possible, so that the difference in the weight of symbol $j$ between any two rows is at most one.\end{theorem}
\noindent\textbf{Proof:} We prove by contradiction. Suppose there exists a symbol $j_1$ and two (row) indices $i_1,i_2$, such that
\beq W_{i_2,j_1} - W_{i_1,j_1} \ge 2. \eeq
Let $W_{i_1,j_1}=a$ and $W_{i_2,j_1}=b$, where $b-a \ge 2$. Since each row sums to $m$, we have
\beq \sum_{j \neq j_1} \left( W_{i_1,j} - W_{i_2,j} \right) \ge 2. \eeq
Let $j_2 \neq j_1$ be such that
\beq W_{i_1,j_2}-W_{i_2,j_2} = \max_{j \neq j_1} \{ W_{i_1,j} - W_{i_2,j} \}. \eeq
Then $W_{i_1,j_2}-W_{i_2,j_2} \ge 1$, hence $W_{i_1,j_2} \ge 1$. Let $W_{i_1,j_2}=c$ and $W_{i_2,j_2}=d$, where $c\ge d+1$.

Construct a matrix $V$ as follows:\\
- For all $i \notin \{i_1,i_2\}$, row $i$ of $V$ equals row $i$ of $W$.\\
- For row $i_1$: $$ V_{i_1,j_1}=a+1,\quad V_{i_1,j_2}=c-1,\quad V_{i_1,j}=W_{i_1,j} \text{ for } j \notin \{j_1,j_2\}. $$
- For row $i_2$: $$ V_{i_2,j_1}=b-1,\quad V_{i_2,j_2}=d+1,\quad V_{i_2,j}=W_{i_2,j} \text{ for } j \notin \{j_1,j_2\}. $$

We now compare throughputs. Define the coefficients $A,B,C$ and $D$ by
$$ A=\frac{m!}{a!\,c!\,\prod_{j\notin\{j_1,j_2\}} W_{i_1,j}!}, \quad B=\frac{m!}{b!\,d!\,\prod_{j\notin\{j_1,j_2\}} W_{i_2,j}!},$$
$$ C=\frac{m!}{(a+1)!\,(c-1)!\,\prod_{j\notin\{j_1,j_2\}} V_{i_1,j}!},$$
$$ D=\frac{m!}{(b-1)!\,(d+1)!\,\prod_{j\notin\{j_1,j_2\}} V_{i_2,j}!}.$$
It suffices to show that
\beq A \times B<C \times D,\eeq
which reduces to \beq\frac{1}{a!c!b!d!}<\frac{1}{(a+1)!(c-1)!(b-1)!(d+1)!},\eeq or equivalently
\beq (a+1)(d+1)<bc . \eeq
This holds since $c \ge d+1$ and $b \ge a+2\,>\,a+1$. Hence $V$ has higher throughput, a contradiction.\endofproof\\[0.5ex]
\noindent\textbf{Corollary~1:} Given $q$, $n = k \times m$, and $\bfw =[w_1, \ldots, w_q]$.
If $\bfw \bmod k = \bfnul$, then $W_{i,j}=\frac{w_j}{k}$, for all $1\le i \le k$, $1 \le j \le q.$
If $w_j=kp_j+r_j$, where $0 \le r_j \le k-1$, then throughput maximization implies that $ W_{i,j} \in \{p_j,\, p_j+1\}$, with $r_j$ rows having $W_{i,j}=p_j+1$ and $k-r_j$ rows having $W_{i,j}=p_j$.\\[0.5ex]

\noindent\textbf{Corollary~2:} Given $q$, $n=k\times m$, and $\bfw=[w_1, w_2, \ldots, w_q]$ with $w_j=kp_j+r_j$, where $0\le r_j\le k-1$ for $1\le j\le q$. Suppose that $W$ maximizes the throughput. The maximum throughput, denoted by $\hat T(\bfw,k,q)$, is 
\beq \hat T(\bfw,k,q)=\log_2 \frac{\left(m!\right)^k}{\prod_{j=1}^q (p_j!)^{k-r_j}((p_j+1)!)^{r_j}}. \label{eqhatT}\eeq
{\bf Observation~1:} We may construct different matrices that all achieve maximum throughput $\hat T(\bfw,k,q)$. 

While Corollary~1 specifies the required multiplicities of each symbol in each column, it does not indicate for the case $\bfw \bmod k \neq \bfnul$ how to distribute the symbols across the rows in order to satisfy the row-sum constraints. This distribution issue is addressed in the next section.
\section{Basic code construction}\label{secbasiccon}
In case $\bfw \mod k=\bfnul$, the code construction is straightforward: all $k$ subwords use the same subword set ${\cal S}(\bfw/k,m)$. Next we assume $\bfw \mod k \neq\bfnul$, and that $L$, $2 \leq L \leq q$, target weights, $w_j$, are not multiples of $k$; in other words 
\beq L = |\{1 \leq j \leq q: w_j \mod k \neq 0 \}|. \eeq 
For convenience of notation, we further assume that $w_j \mod k \neq 0$, $j=1, \ldots, L$ and $w_j \mod k = 0$, $j=L+1, \ldots, q$. Let $v_j=w_j/k$, $j=L+1, \ldots, q$ and $p_j=\left\lfloor\frac{w_j}{k}\right\rfloor$, $j=1, \ldots, L$. If $w_j=kp_j+r_j$, where $r_j$ is the remainder, i.e., $0\le r_j\leq k-1$, then, see Corollary~1, the optimal weight distribution of symbol $j$ is $(k-r_j)$ subwords of weight $p_j=\lfloor{w_j/k}\rfloor$ and $r_j$ subwords of weight $(p_j+1)$.

A key parameter in the optimal basic code construction is the non-negative integer denoted by $\gamma$, defined as:
\beq \gamma = \frac{1}{k} \sum_{j=1}^L r_j. \eeq
We show that $\gamma$ is an integer. We have 
\beq \sum_{j=1}^L r_j = \sum_{j=1}^L w_j  - k \sum_{j=1}^L p_j .\eeq  
Since 
\beq \sum_{j=1}^L w_j+k\sum_{j=L+1}^q v_j = k \times m,   \eeq
we conclude that $\sum_{j=1}^L r_j \mod k = 0$, so that $\gamma$ is an integer. Since for all $1\leq j \leq L$, $0 \leq r_j\leq k-1$, we infer that 
\beq 0\leq \gamma \leq L-1. \eeq
The case $\gamma=0$ is equivalent to the case $\bfw \mod k=\bfnul$. 

We start by writing down the intermediate $k \times q$ matrix, denoted by $W'$, where $W'_{i,j} = p_j$, $1\leq i\leq k$,
$1\leq j\leq q$, that is
\beq W' =\left[ \begin{array}{lllllll}
p_1& p_2& \ldots & p_L& v_{L+1}&\ldots& v_q \\p_1& p_2& \ldots & p_L& v_{L+1}&\ldots& v_q \\
\vdots\\ p_1& p_2& \ldots & p_L& v_{L+1}&\ldots& v_q \end{array} \right ]. \label{eqp1p2} \eeq
The row sums of $W'$ are all equal and given by 
\begin{eqnarray} \sum_{j=1}^L p_j + \sum_{j=L+1}^q v_j &=& \frac{1}{k} \sum_{j=1}^L (w_j-r_j)+ \frac{1}{k}\sum_{j=L+1}^q w_j \nonumber \\ &=& m-\gamma. \end{eqnarray} 
Clearly, in order to satisfy the row-sum conditions we must increment in each row $\gamma$ elements from $p_j$ to $p_j+1$. The $\gamma$ positions are judiciously chosen as shown below.
\subsection{General construction}
A maxentropic $k \times q$ weight matrix $W$ can be constructed by invoking the Round-Robin algorithm.\\[0.5ex]
\noindent\textbf{Round-Robin Construction}\\
\noindent{\color{blue} Input:} Alphabet $q$, number of subwords $k$, and target composition vector $\bfw \in Q_q(km)$.\\
\noindent{\color{blue} Initialization:}\\
\noindent {\color{blue} For} $j=1$ {\color{blue} to} $q$ {\color{blue} do} \\
$p_j \leftarrow \lfloor w_j/k \rfloor; r_j \leftarrow w_j-kp_j$. \\ 
\noindent {\color{blue} For} $j=1$ {\color{blue} to} $q$ {\color{blue} do} \\ 
\noindent {\color{blue} For} $i=1$ {\color{blue} to} $k$ {\color{blue} do} \\
$W_{i,j} = p_j.$\\ 
\noindent {\color{blue} Begin Round-Robin assignment:}\\
{\color{blue} Set} $t=1$.\\ 
\noindent {\color{blue} For} $j=1$ {\color{blue} to} $q$ {\color{blue} do} \\ 
\noindent {\color{blue} For} $i=1$ {\color{blue} to} $r_j$ {\color{blue} do} \\
$W_{t,j} \leftarrow W_{t,j}+1$; $t \leftarrow \left\{ \begin{array}{ll} t+1,& t<k,\\1,& t=k.\end{array} \right.$\\
{\color{blue} End assignment.}\\
\begin{theorem} \label{theoRR} \emph{The Round-Robin construction generates a valid weight matrix $W$ that achieves maximum throughput.}\end{theorem}
{\bf Proof:} We first prove that the column sums are correct. Fix a column $j$. Initially each entry in column $j$ is equal to $p_j$. During the construction, $r_j$ elements of column $j$ are incremented. Therefore
\beq \sum_{i=1}^k W_{i,j}= kp_j+r_j= w_j . \eeq
Thus, all column sums are correct. We next prove that the row sums are satisfied. The row pointer $t$ cycles through 
$1,2, \ldots, k,1,2,\ldots, k,\ldots.$ Therefore every block of $k$ consecutive increments adds exactly one unit to each row. Since the total number of increments is $k\gamma$, there are exactly $\gamma$ complete cycles. Hence every row receives exactly $\gamma$ increments. Initially, every row has sum $\sum_{j=1}^q p_j=m-\gamma.$ So that after receiving $\gamma$ increments, every row has the correct sum $m$. Hence, since the row- and column-sums are satisfied $W$ is valid. 

We next prove that $W$ is maxentropic by showing that every column is flat. Fix a column $j$. The algorithm performs $r_j$ increments in column $j$, where $0\leq r_j \leq k-1$. Since less than $k$ increments are performed while processing column $j$, the cycle row pointer cannot visit the same row twice in that column. Hence, each entry in column $j$ is incremented either zero or one time. Therefore $W_{i,j}\in\{ p_j,p_j+1\}$ for all $i,j$. 

Since every column of $W$ is flat, the row-sum and column-sum constraints are satisfied, we infer that, according to Corollary~1, the matrix $W$ is maxentropic. \endofproof
\begin{example} Let $q=4$, $k=6$, $m=10$, $n=km=60$, and $\bfw=[17,14,13,16] \in Q_4(60)$. We initialize
\beq W=\left[\begin{array}{cccc}2& 2& 2& 2\\2& 2& 2& 2\\ 2& 2& 2& 2\\2& 2& 2& 2\\2&2&2&2\\2&2&2&2\\\end{array} \right]. \eeq
The row pointer starts at $t=1$. We have $r_1=5$. Therefore rows $1,2,3,4,5$ are incremented in column~1, so that we obtain 
\beq W^{(1)}=\left[\begin{array}{cccc}{\color{blue} 3}& 2& 2& 2 \\{\color{blue} 3}& 2& 2& 2\\{\color{blue} 3}&2&2&2\\{\color{blue} 3}& 2& 2& 2\\{\color{blue} 3}& 2& 2& 2\\2&2&2&2\\\end{array}\right]. \eeq
For column~2, we have $r_2=2$. The current pointer is $t=6$, so that rows~6 and~1 are incremented in column~2, obtaining: 
\beq W^{(2)}=\left[\begin{array}{cccc}3& {\color{blue}  3}& 2& 2 \\3& 2& 2& 2\\ 3& 2& 2& 2\\3& 2& 2& 2\\3& 2& 2& 2\\2&{\color{blue} 3}&2&2\\\end{array}\right]. \eeq
Eventually, we obtain the weight matrix 
\beq W =\left[\begin{array}{cccc}3& 3& 2& 2 \\3& 2& 3& 2\\ 3& 2& 2& 3\\3& 2& 2& 3\\3& 2& 2& 3\\2& 3& 2&3\\ 
\end{array}\right]. \eeq \endofproof \end{example}
For notational convenience, we define the $K\times q$ shortened weight matrix of non-negative integers
\beq W_{\bfu}=\left[\begin{array}{c}\bfw_1\\\bfw_2\\ \vdots\\\bfw_K\end{array}\right],\label{eqvibfw3} \eeq
where each row $\bfw_i$, $1\leq i\leq K$, $K \leq k$, is a distinct weight vector and an element of $Q_q(m)$. In conjunction with the shortened weight matrix, $W_{\bfu}$, we define the \emph{multiplicity vector} $\bfu=[u_1,\ldots,u_K]$, $1\leq u_i \leq k$, where $u_i$ denotes the multiplicity of weight vector $\bfw_i$. The vector $\bfu$ satisfies the sum condition
\beq \sum_{i=1}^K u_i = k.\label{eqvibfw2}\eeq 
We have defined a proper encoder if we are able to find a matrix, $W_{\bfu}$, and a multiplicity vector, $\bfu$, that satisfy 
\beq \bfu W_{\bfu} = \bfw . \label{eqWT} \eeq
For example, let $q=5$, $k=5$, $m=20$, $n=100$, and $\bfw=[41,21,9,18,11] \in Q_5(100)$, then we can write down
\beq \bfu_1^T= \left [\begin{array}{c} 1\\3\\1 \end{array} \right], \quad W_{\bfu_1} =\left[ \begin{array}{lllll}8& 4&2 &3&3\\8& 4&2 &4&2\\9& 5&1 &3&2\\\end{array}\right]  \label{ex123a}\eeq
and
\beq \bfu_2^T=\left [\begin{array}{c} 1\\1\\2\\1 \end{array} \right], \quad W_{\bfu_2} =\left[ \begin{array}{lllll}8&5&2&3 &2\\8& 4&1 &4&3\\8&4&2&4&2\\9&4&2&3&2\\\end{array}\right].\label{ex123b}\eeq
We may verify, using (\ref{eqWT}), that both configurations define a proper encoder and that, using Corollary~1, they both achieve maximum throughput.

The Round-Robin algorithm is a general method for establishing a maxentropic matrix $W$. We describe, in the next subsections, the special cases $\gamma=1$ and $\gamma=L-1$, where the maxentropic $W$ can be described explicitly.
\subsection{Case $\gamma=1$}
For $\gamma=1$ define the $L \times q$ shortened weight matrix
\beq W_{\bfu} = \left[ \begin{array}{lllllll}
p_1+1& p_2& \ldots   & p_L&   v_{L+1}&\ldots& v_q \\p_1&   p_2+1& \ldots & p_L&   v_{L+1}&\ldots& v_q \\
\vdots\\p_1&   p_2& \ldots   & p_L+1& v_{L+1}&\ldots& v_q \end{array} \right ]. \nonumber \eeq
The column-sum conditions are satisfied if 
\beq p_j \sum_{i=1}^L u_i + u_j  = w_j, \quad 1 \leq j \leq L  \label{eqccon} .\eeq 
By definition $\sum_{i=1}^L u_i=k$, so that we obtain
\beq u_j=w_j-p_j k = r_j, \quad j=1, \ldots, L. \label{eqdefus} \eeq 
According to Corollary~1, the code constructed above for $\gamma=1$ achieves maximum throughput as each symbol $j$ has $r_j$ subwords of weight $(p_j+1)$ and $(k-r_j)$ subwords of weight $p_j=\lfloor {w_j/k} \rfloor$.\\[1ex] 
\begin{example} \label{conmod} Let $q=4$, $m=10$, $k=10$, $n=100$, and $\bfw=[24,43,23,10] \in Q_4(100)$. We simply find $L=3$, $p_1=2$, $p_2=4$, $p_3=2$, so that $\gamma=(4+3+3)/10=1$. We find, using (\ref{eqdefus}), that 
\beq \bfu^T=\left[\begin{array}{c}4\\3\\3\end{array}\right],\quad W_{\bfu}=\left[\begin{array}{cccc}3&4&2&1\\2&5&2&1\\2&4&3 &1\end{array}\right]\eeq
define a valid encoder. The throughput is $\hat T(\bfw,k,q)=134.00$, which amounts to 76.95\% of capacity. \endofproof\end{example}
\subsection{Case $\gamma=L-1$}
For the case $\gamma=L-1$ define the $L \times q$ shortened weight matrix 
\beq W_{\bfu} =\left[ \begin{array}{llllllll} 
p_1& p_2+1&\ldots & p_L+1 &v_{L+1} &\ldots & v_{q}  \\
p_1+1 & p_2   & \ldots & p_L+1 &v_{L+1} &\ldots & v_{q}\\
\vdots\\p_1+1& p_2+1 &\ldots& p_L &v_{L+1} &\ldots & v_{q} 
\end{array}\right ].\label{eqrows11} \eeq
The column-sum conditions are satisfied if
\begin{eqnarray} u_j=k-r_j, \quad 1 \leq j \leq L. \label{eqkri} \end{eqnarray}
The maxentropic $L \times q$ shortened weight matrix $W_{\bfu}$ presented is unique for the cases $\gamma=1$ and $\gamma=L-1$. 

\subsection{Complexity considerations}\label{comcon}
In an implementation of the coding scheme described above, the silicon area occupied by the look-up tables (LUTs) is expected to be a major contributor to the overall hardware cost. The fundamental building block of the proposed code design is a LUT that maps binary input data to an $q$-ary codeword with a prescribed weight. 

A LUT accepting $\nu$ input bits and generating an $m$-symbol $q$-ary output requires, in a straightforward ROM implementation, 
\beq 2^\nu m\lceil\log_2q\rceil \eeq 
bits of storage. It depends of the specific implementation at hand how we compute the total ROM. Let $W_{\bfu}$ be the weight matrix found after running the Round-Robin algorithm. In case all ROMs are addressed in parallel, we have  
\beq  M_{1,\mathrm{LUT}} = m\lceil\log_2q\rceil \sum_{i=1}^K \bfu_i  2^{\nu_i} , \eeq
where $M_{1,\mathrm{LUT}}$ denotes the total memory required for the LUT implementation, where 
\beq \nu_i = \lfloor \log_2 |{\cal S}(\bfw_i,m)|\rfloor , \quad 1 \leq i \leq  K,\eeq 
and $\bfw_i$ denotes the $i$th row of $W_{\bfu}$. In a less speed demanding implementation, where the number of ROMs is minimized in order to save on silicon, we obtain
\beq  M_{2,\mathrm{LUT}} = m \lceil\log_2q\rceil \sum_{i=1}^K 2^{\nu_i} . \eeq
Since the truncated set sizes, $2^{\nu_i}$, depend exponentially on the parameter $m$ as $\nu_i$ grows linearly with $m$, we conclude that $m$ has a major influence on the code's cost and performance. A small $m$ generally makes the LUTs easier to implement, but can reduce coding efficiency. On the other hand, a larger $m$ may improve throughput, but increases the overall LUT size and implementation complexity. 

For fixed $m$ and $q$, each subword encoding operation can be performed using a LUT of bounded size. Since there are $k=n/m = \mathcal{O}(n)$ subwords, the basic encoding scheme requires $k$ lookup operations, resulting in $\mathcal{O}(n)$ sequential encoding time. In the concatenated coding scheme, see next sections, an additional encoding operation, $g$, is required to generate a control sequence $\bfc$ of length $k$. If the mapping $g$ is implemented using a LUT, the overall sequential encoding complexity remains $\mathcal{O}(n)$, since $k=n/m=\mathcal{O}(n)$ for fixed $m$. Otherwise, the overall encoding complexity depends on the specific implementation of $g$, such as enumerative encoding or additional coding layers.

The following section presents concatenated constant-composition codes that may offer a larger throughput at the expense of extra ROM storage.
\section{Concatenated constant-composition codes}\label{seccccc}
\begin{figure}\centerline{\psfx{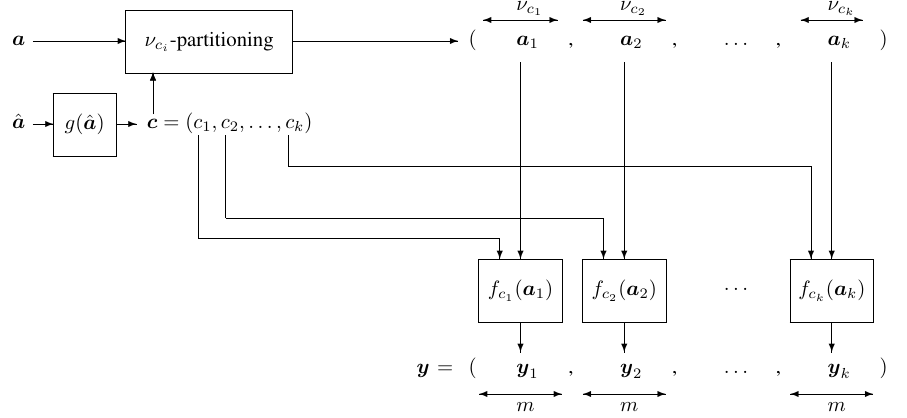}{8.5cm}}\vspace*{0.1cm}\caption{Basic block diagram of a concatenated constrained code. The source data are partitioned into two parts, denoted by a first part $\hat\bfa$ and a second part $\bfa$. The first part $\hat\bfa$ is mapped to a constrained codeword $\bfc\in {\bf C}$ by the mapping $\bfc=g(\hat\bfa)$. The second part $\bfa$ is partitioned, under the control of $\bfc$, into $k$ segments $\bfa_t$ of length $\nu_{c_t}$, $t=1,2, \ldots,k$, and are subsequently translated into the final codeword $\bfy=(\bfy_1, \ldots, \bfy_k)$ using functions $\bfy_t= f_{c_t}(\bfa_t)$ for $t=1,2, \ldots, k$. \label{figccc1}}\end{figure}

Figure~\ref{figccc1}, taken from~\cite{I91}, shows a basic block diagram of a dual layer, or {\it concatenated constrained} code. As in the basic approach, outlined in Section~\ref{secbasic}, a codeword $\bfy$ is partitioned into $k$ subwords, $\bfy_i$, of length $m$. 

In a concatenated constrained code~\cite{I91}, $(\ell+\ell_c)$-bit source data are partitioned into two major parts, denoted by $\hat\bfa$ and $\bfa$ of length $\ell_c$ and $\ell$ bits, respectively. The $\ell_c$-bit data, $\hat\bfa$, are mapped to codeword $\bfc=(c_1, \ldots, c_k)$, $1\leq c_i \leq K$, $K \leq k$, by the bijective mapping $g:\{0,1\}^{\ell_c} \rightarrow \bf{C}$, where $\bfc \in {\bf C}$. It is assumed that the size of $\bf{C}$ is a power of two by pruning a possible larger one. Each $\bfc\in{\bf C}$ satisfies the condition
\beq \sum_{i=1}^k \bfw_{c_i} = \bfw, \quad \bfw_{c_i} \in Q_q(m)\mbox{ and } \bfw \in Q_q(n), \label{eqsumbfw} \eeq
where $\bfw_i$, $1\leq i\leq K$, are predefined, distinct, weight vectors as defined by the $K \times q$ shortened weight matrix $W_{\bfu}$, see (\ref{eqvibfw3}).
The source data $\bfa$ are partitioned, under the control of $\bfc$, into $k$ segments $\bfa_t$ of length $\nu_{c_t}$ bits, where $\bfa=(\bfa_1, \bfa_2, \ldots, \bfa_k)$ and $\sum_{i=1}^k\nu_{c_i}=\ell$. 

The $k$ segments $\bfa_t$ are translated into the $m$-symbol subwords $\bfy_t \in {\cal S}(\bfw_{c_t},m)$, using $\bfy_t= f_{\bfw_{c_t}}(\bfa_t)$, for $t=1,2, \ldots, k$. As a result, the weight of $\bfy$ equals $\bfw(\bfy)=\bfw$, since, see (\ref{eqsumbfw}), 
\beq \bfw(\bfy) = \sum_{i=1}^k \bfw(\bfy_i) = \sum_{i=1}^k \bfw_{c_i} = \bfw. \eeq
Note that the codeword $\bfc$ is not transmitted. Decoding of both the source data, $\hat\bfa$ and $\bfa$, is straightforward. The decoder partitions the received $\bfy$ into $k$ $m$-symbol subwords. The $k$ $m$-symbol subwords are uniquely translated into $k$ segments $\bfa_t=f^{-1}(\bfy_t)$ of length $\nu_t$, $1 \leq t \leq k$. As the mapping $c_i$ to ${\cal S}(c_i,m)$, $1\leq i \leq k$, is bijective, the decoder can uniquely determine the vector $\bfc$ by observing the composition of the $m$-symbol subwords. Using $\hat\bfa= g^{-1}(\bfc)$, the original source data, $\hat\bfa$, is decoded from the received $\bfy$.

It is assumed that the functions $g$ and $f_i$ and their reverses at the decoder's site are preferably realized by a small number of compact LUTs. While the block diagram in Figure~\ref{figccc1} illustrates the code system using $k$ separate LUTs, in practice only $K$, $K\leq k$, distinct tables are needed. 

The codeword, $\bfc$, is drawn from ${\bf C}={\cal S}(\bfu,k)$, where ${\bf C}$ is a constant-composition code over the $K$-symbol alphabet, $\Sigma_K$, and the vector $\bfu$ specifies its composition. The combined number of available codewords of the concatenated code, denoted by $V$, is given by
\beq V = \Lambda  |{\bf C}|  , \eeq 
where
\beq |{\bf C}| = |{\cal S}(\bfu,k)| \eeq and \beq  \Lambda = \prod_{i=1}^K |{\cal S}(\bfw_i,m)|^{u_i} \label{eqcals13}. \eeq
The throughput of the coded system, denoted by $T$, is defined as
\beq T = \log_2 V = \ell_c+\ell ,\eeq 
where 
\beq \ell_c = \log_2|{\bf C}|=\log_2 |{\cal S}(\bfu,k)|\eeq 
and 
\beq \ell = \log_2\Lambda=\sum_{i=1}^K u_i\log_2|{\cal S}(\bfw_i,m)|.\eeq
Note that in a practical binary realization, both $\ell_c$ and $\ell$ must be integers by truncating capacities to integer bit lengths. In the main exposition, we deal in our computations with the `ideal', that is untruncated, values of $\ell_c$ and $\ell$, while in the worked examples~\ref{exW1} and~\ref{exW2}, only we use integer values.

For fixed $m$ and $q$, determining the compositions and decoding the $k$ subwords using inverse LUTs require $\mathcal{O}(n)$ time. The overall decoding complexity additionally depends on the implementation of $g^{-1}$. Since the subwords are decoded independently, error propagation in the first layer is limited at the subword level. In particular, a single error can be detected by checking the prescribed composition of the second-layer codeword. 

In the next section, we describe methods for designing concatenated $q$-ary constant-composition codes, where we employ the Round-Robin algorithm for generating the main parameters. 
\section{Constructing concatenated $q$-ary constant-composition codes}\label{secduallayer}

\subsection{Optimization of concatenated constant-composition codes}
The general Round-Robin algorithm solves the basic weight-matrix construction problem, but this does not automatically establish a general solution for designing optimal concatenated-layer constructions. The design problem of a concatenated constant-composition code can be formulated as selecting the basic design parameters $(m,k,K,W_{\bfu},\bfu)$ to maximize the realizable throughput, subject to constraints on memory and implementation complexity. The additional ROM storage of the second layer equals
\beq  k\lceil\log_2K\rceil 2^{\lfloor\ell_c\rfloor} . \eeq
An overall throughput maximization connects the mathematical construction to a practical engineering design problem. Such a practical design, including the difficulty of power of two truncations, is very hard to find, and general formulations could not be established yet.

For the case $\gamma=0$, (i.e. $\bfw \mod k =\bfnul$), the maxentropic shortened weight matrix has a single row ($K=1$) equal to $\bfv=\bfw/k$ and multiplicity $k$. In this setting, a second layer cannot be introduced without modifications to the weight matrix. Such a modification inevitably reduces the throughput, which creates a subtle trade-off for the designer between first-layer and second-layer throughput. We show that the additional information gained from the second layer can compensate for, and in most cases even outweigh, the loss incurred in the first layer.
\subsection{$\gamma=0$, $K$ even, $k\mod K=0$}\label{secKeven}
With the following construction we can establish a valid (non-optimal) matrix $W_{\bfu}$, with $K$ distinct rows for the case $\gamma=0$. The designer judiciously selects a suitable value for the number of distinct LUTs used in the first layer, $K$, where $K$ even, and $k\mod K = 0$. 

\noindent {\bf Construction 1:} Define the ternary vector $\bfe=(e_1,e_2,\ldots,e_q)$, $e_i\in\{-1,0,1\}$, and let $E$ be the set of vectors $\bfe$ that satisfy $\sum_{i=1}^q e_i=0$ and $\sum_{i=1}^q |e_i|=2$, and if $e_{i_1}=+1$ and $e_{i_2}=-1$ then $i_2>i_1$. We find $|E|=q(q-1)/2$. Let $\bfv=[v_1,\ldots,v_q]=\bfw/k$, $\bfv\in Q_q(m)$. Note that $v_i\geq 1$ since we assumed $w_i>0$, $1 \leq i \leq q$. For $\bfe \in E$, define the (distinct) pair of weight vectors $\bfw_{2i-1}$ and $\bfw_{2i}$, $1\leq i\leq K/2 \leq |E|=q(q -1)/2$, by
\beq \bfw_{2i-1} = \bfv-\bfe , \nonumber\eeq \beq \bfw_{2i} = \bfv+\bfe \label{eqvqK76}. \eeq
Both vectors $\bfw_{2i-1}$ and $\bfw_{2i}$ are elements of $Q_q(m)$. The $K \times q$ shortened weight matrix, $W$, defined by the rows $\bfw_i$, $1\leq i\leq K$, plus the multiplicity vector, $\bfu$, where $u_i=k/K$, $1\leq i \leq K$, define a proper encoder.\endofproof\\[0.5ex]

\subsubsection{Analysis of Construction 1} For the simplest case, $K=2$, we obtain
\beq W_{\bfu} =\left[\begin{array}{llllllll} v_1&v_2&\ldots &v_{i_1}-1&\ldots &v_{i_2}+1 &\ldots &v_q \\
v_1 &v_2 &\ldots &v_{i_1}+1 &\ldots &v_{i_2}-1 &\ldots &v_q \end{array} \right ]. \nonumber \eeq
The number of available codewords, denoted by $V_2$, is 
\beq V_2 = |{\bf C}| . \Lambda, \eeq 
where 
\beq  |{\bf C}| = |{\cal S}([k/2,k/2],k)| = {{k} \choose {\frac{k}{2}}},\eeq
\beq \Lambda = |{\cal S}(\bfw_1,m)|^{\frac{k}{2}} . |{\cal S}(\bfw_2,m)|^{\frac{k}{2}},\eeq 
$$|{\cal S}(\bfw_1,m)|={\frac{m!}{v_1!v_2!\cdots (v_{i_1}-1)!\cdots (v_{i_2}+1)!\cdots v_q!}},$$
and 
$$|{\cal S}(\bfw_2,m)|={\frac{m!}{v_1!v_2! \cdots (v_{i_1}+1)!\cdots (v_{i_2}-1)!\cdots v_q!}}.$$
Working out yields
\beq \Lambda=|{\cal S}(\bfv,m)|^k \left(\frac {v_{i_1} v_{i_2}}{(v_{i_1}+1)(v_{i_2}+1)} \right)^{\frac{k}{2}}.\eeq 
We compare the throughput of the concatenated $q$-ary constant-composition code, denoted by $T_2=\log_2 V_2$, with that of the basic code, where all $k$ $m$-symbol subwords are drawn from the set ${\cal S}(\bfv,m)$. The throughput of the basic code, denoted by $T_0$, is given by 
\beq T_0=\log_2 V_0 = k \log_2 |{\cal S}(\bfv,m)|, \eeq
so that the net increase in throughput is
\beq  T_2 - T_0 = \log_2{{k} \choose {\frac{k}{2}}} - k \beta,  \label{eqbeta1}\eeq
where 
\beq \beta=\frac{1}{2} \log_2 \frac{(v_{i_1}+1)(v_{i_2}+1)}{v_{i_1} v_{i_2}}.\label{eqbeta2} \eeq
The difference in throughput relative to the basic code, see (\ref{eqbeta1}), consists of two terms: the additional throughput, $\log_2|{\bf C}|$, carried by the codeword $\bfc \in {\bf C}$, and the loss term $k\beta$, which depends on the weights $v_{i_1}$ and $v_{i_2}$. We infer from (\ref{eqbeta2}) that, in order to maximize the throughput, the indices $i_1$ and $i_2$ should be chosen to correspond to the two largest elements among the $q$ weights. The next example works out a case $K=4$.\\[1ex]
\begin{example} Let $q=4$, $n=512$, and $\bfw=[160,128,128,96]$. The capacity equals $C(\bfw,n)= 998.90$. Choose $m=16$, $k=32$, and $K=4$. The throughput of the basic encoder is $T_0=k \log_2 |{\cal S}(\bfv,m)|=818.83$. Let $\bfe_1=[1,-1,0,0]$ and $\bfe_2=[1,0,-1,0]$. We have $\bfv=\bfw/k= [5,4,4,3]$, so that   
\beq \bfu^T= \left [\begin{array}{c} 8\\8\\8\\8 \end{array} \right], \quad W_{\bfu} =\left[ \begin{array}{cccc}4 &5 &4 &3\\ 6 &3 &4 &3\\ 4 &4 &5 &3\\ 6 &4 &3 &3\end{array} \right ]. \eeq
We obtain 
\beq \ell= \sum_{i=1}^K u_i \log_2|{\cal S}(\bfw_i,m)| = 809.47 \eeq 
and 
\beq \ell_c=\log_2 |{\cal S}(\bfu,k)| = 56.47.\eeq
The combined throughput equals $T=\ell+\ell_c=865.94$ bits, which corresponds to 86.7\% of the capacity $C(\bfw,512)$.  
If the set sizes are truncated to a power of two, as discussed in Subsection~\ref{comcon}, we yield a throughput of 856 bits. 

At first sight, five LUTs, namely four for ${\cal S}(\bfw_i,m)$, $1 \leq i \leq 4$, and one for the set ${\bf C}$, are required. Observe that the weight vectors $\bfw_1=[4,5,4,3]$ and $\bfw_3=[4,4,5,3]$ have permuted elements. Consequently, a single LUT suffices for both by appropriately renaming the LUT's output symbols. The same applies for the vectors $\bfw_2$ and $\bfw_4$. Thus, two distinct first-layer LUTs and one second-layer LUT suffice when permutation-related weight vectors share a table.
\begin{table}[ht]\begin{center}\caption{\protect\small 
Examples of codes for $n=512$, $q=4$, $m=16$, $k=32$, $\bfw=[160,128,128,96]$, for basic code, $K=2, 4$,~and 8.}\label{tabnbfu15} \begin{tabular}{c|cc} \hline $K$ &$T$ &$\eta$ \\\hline 
basic &818.83 &0.820\\2 &838.63 &0.840\\4 &865.94 &0.867\\8 &889.84 &0.890\\\hline \end{tabular} \end{center} \end{table}

Table~\ref{tabnbfu15} shows results of computation for the same code of length $n=512$, $q=4$, $m=16$, $k=32$, $\bfw=[160,128, 128,96]\in Q_4(512)$, for basic code (no 2nd layer), and $K=2$,~4~and 8. Note that in a practical implementation, the throughputs and efficiencies are lower than the ones listed due to truncations to the nearest power of two. We observe that, on the one hand, increasing $K$ leads to higher throughput $T$ and improved efficiency $\eta = T/C(\bfw,n)$. On the other hand, this efficiency gain comes at the cost of a higher number of LUTs.\endofproof\\[1ex] \end{example}

\subsection{Balanced codes}\label{secbal123}
In a balanced code, all $q$ alphabet symbols appear equally often~\cite{W11}. Hence, $n \mod q =0$ and $\bfw=\frac{n}{q}\bfone$. We exclude the case $q=n$, i.e. $\bfw=\bfone$, which corresponds to a permutation code. Let $k \mod K =0$ and $\bfv=\bfw/k=r\bfone$, where the integer $r$ is given by
\beq r=\frac{n}{k q}= \frac{m}{q}. \eeq 
Following Construction~1, described in Subsection~\ref{secKeven}, we obtain for the multiplicity vector $\bfu=\frac{k}{K}\bfone$. The weight vectors, $\bfw_i$, $1 \leq i \leq K$, are defined by (\ref{eqvqK76}). We notice that all subword weight vectors $\bfw_i$ have $q-2$ elements equal to $r$, one equal to $r-1$, and one equal to $r+1$, so that the sets ${\cal S}(\bfw_i,m)$, $1 \leq i \leq K$, have the same cardinality, namely
\begin{eqnarray} |{\cal S}(\bfw_i,m)| &=& \frac{m!} {(r-1)!(r+1)!(r!)^{q-2}}\nonumber \\
&=&  \frac{r}{r+1} \frac{m!}{(r!)^q}, \quad  1 \leq i \leq K, \end{eqnarray}
so that the number of balanced codewords, denoted by $V_4$, equals
\beq V_4 = \frac{k!}{(\frac{k}{K}!)^K} \left(\frac{r}{r+1}\right)^{k}\left(\frac{m!}{(r!)^q}\right)^k .  \eeq
The net increase in throughput with respect to that of the basic code, $T_0$, is 
\beq  T_4-T_0 = \log_2 \frac{k!}{(\frac{k}{K}!)^K} - k \beta_4  ,\eeq
where $T_4=\log_2 V_4$, and 
\beq  \beta_4 = \log_2 \frac{r+1}{r} = \log_2 \frac{m+q}{m} . \eeq 
The second layer code, ${\bf C}$, is a $K$-ary constant-composition balanced code with weight vector $\frac{k}{K}\bfone$. In the next example we work out a construction of a balanced code. 
\begin{example} Let $q=4$, $n=288$, $m=24$, $k=12$, $K=6$, and $\bfw=72[1,1,1,1] \in Q_4(288)$. The capacity equals $C(\bfw,288)= 563.76$. After working out we obtain $\bfv=\bfw/k=[6,6,6,6]$, and  
\beq \bfu^T = \left[\begin{array}{c} 2\\2\\2\\2\\2\\2 \end{array} \right], 
\quad W_{\bfu}=\left[ \begin{array}{cccc} 5&7&6&6\\7&5&6&6\\5&6&7&6\\7&6&5&6\\5&6&6&7\\7&6&6&5  \end{array} \right ]. \eeq
We obtain 
$$ \ell=\sum_{i=1}^6 u_i \log_2 |{\cal S}(\bfw_i,m)|= 12 \log_2 \frac{24!}{5!6!6!7!} = 490.17$$ 
and 
$$ \ell_c = \log_2 |{\cal S}(\bfu,k)| = \log_2 \frac{12!}{(2!)^6} = 22.84.$$
The combined throughput equals $T=\ell+\ell_c=513.01$ bits, which corresponds to 91\% of the capacity. The maximum entropy of the  basic code equals $12\log_2 \frac{24!}{(6!)^4}=492.84$. There is, however, an important distinction between ideal and realizable throughput. The first-layer capacity per subword is $\lfloor40.84785\rfloor=40\text{ bits}$. 
The second-layer capacity is $\lfloor22.838\rfloor=22$ bits. Consequently, the realizable throughput is $12 \times 40+22=502$ bits. Thus, the realizable efficiency is 89.04\%

There are six first-layer weight vectors but only one distinct LUT is needed, assuming output-symbol relabelling. Note that the look-up tables of the first layer are too large for a possible implementation with a ROM. In Section~\ref{secexamples}, we show that other options for implementing the code are available.\endofproof\\[1ex]\end{example}
\subsection{The cases $\gamma=1$ and $\gamma=L-1$}
For the case $\gamma=1$, we simply find from (\ref{eqdefus}) the multiplicity vector $\bfu$, $u_j=r_j=w_j-k p_j$, where $p_j=\lfloor w_j/k \rfloor$, $1 \leq j \leq q$. Then, the throughput of the second layer equals
\beq \ell_c= \log_2 |{\cal S}(\bfu,k)|=\log_2 \frac{k!}{r_1! r_2! \ldots r_q!} .\eeq
For the case $\gamma=L-1$ we similarly obtain, see (\ref{eqkri}), the multiplicities $u_j=k-r_j$, $1 \leq j \leq q$, so that the throughput of the second layer equals
\beq \ell_c= \log_2 |{\cal S}(\bfu,k)|=\log_2 \frac{k!}{(k-r_1)! (k-r_2)! \ldots (k-r_q)!}.  \eeq 
The throughput, $\hat T(\bfw,k,q)$, of the first layer is given by (\ref{eqhatT}). 

\section{Code examples}\label{secexamples} 
In this section, we discuss practical implementation issues and illustrate the preceding concepts with two worked examples. 

We begin with a simple worked example to illustrate how capacity truncation can significantly reduce the overall throughput. Both examples are constructed after running the Round-Robin algorithm, without conducting further optimization steps.
\begin{example}\label{exW1} Let $q=4$, $n=180$ and $\bfw=[20,60,22,78]$. We have $C(\bfw, n)=308.5802$. Choose $m=12$ so that $k=180/12=15$. We simply find by the Round-Robin algorithm that
\beq \bfu^T=\left [\begin{array}{c} 3\\7\\5 \end{array} \right], 
\quad W_{\bfu}=\left[\begin{array}{cccc} 1&4&1&6\\1&4&2&5\\2&4&1&5\end{array} \right ]. \eeq
The capacities of the four weight vectors are $C([1,4,1,6],m)=14.759$, $C([1,4,2,5],m)=C([2,4,1,5],m)=16.344$. The second layer has a capacity of $\ell_c=C(\bfu=[3,7,5],k=15)=18.4591$. This yields a total untruncated throughput of $T=258.8582$ bits, which amounts to 83.89\% of the target capacity $C(\bfw,n)=308.5802$. 

In order to implement this code, we truncate the capacities to the largest integer not exceeding the base-2 logarithm,
that is, 14, 16, 16, and~18~bits, respectively. Then we obtain a combined throughput of $3\times 14+7\times 16+5\times 16+18=252$ bits, which amounts to 81.66\% of the upper bound $C(\bfw,n)$. 

Assuming output-symbol relabelling, only two distinct first-layer LUTs are needed, rather than three. The code can therefore be implemented using two first-layer LUTs and one second-layer LUT. \endofproof \end{example}
In the next worked example, the codeword length is set to $n=2520$.
\begin{example}\label{exW2} Let $q=4$, $n=2520$ and $\bfw=[200,600,220,1500]$. We have $C(\bfw, n)= 3853.9910$. We choose $m=15$, so that $k=168$. We obtain the following weight matrix after running the Round-Robin algorithm:
\beq \bfu^T=\left[\begin{array}{c} 40\\96\\20\\12 \end{array}\right], 
\quad W_{\bfu}=\left[\begin{array}{cccc} 1&3&2&9\\1&4&1&9\\2&3&1&9\\2&3&2&8\end{array} \right]. \eeq
The truncated capacities of the four weight vectors of the first layer are 18, 17, 18, and 20~bits, respectively. The truncated capacity of the second layer equals 257~bits. Thus the overall throughput of the two-layer code is 3209 bits, that is, 83.26\% of $C(\bfw,n)$. Evidently, the LUT of the second layer (257~bits wide) cannot be implemented with a simple ROM, and we may decide to implement the LUT by enumerative encoding or by replacing it by two more coding layers. Below we consider the second option. 

The second layer LUT that converts binary data into a quaternary symbol of length $n'=k=168$ with weight vector $\bfu=[40,96,20,12]$ can be implemented by a total of three LUTs, which is described by
\beq  \bfu^T  =\left[ \begin{array}{c} 8\\4 \end{array} \right], 
\quad W_{\bfu}=\left[ \begin{array}{cccc} 3&8&2&1\\4&8&1&1 \end{array} \right ]. \eeq
The sizes of the LUTs are 17 and 16 for the 1st layer plus~8 bits for the 2nd layer, so that all LUTs are within the reach of implementation by current ROMs. The throughput equals $8\times 17+4\times 16+8=208$, which yields an implementation loss of $257-208=49$ bits, so that in total 3160 source bits can be translated into a quaternary codeword of length $n=2520$, which amounts to an overall 82\% efficiency. 

Note that the first and third weight vectors are permutations: $[1,3,2,9]$ and $[2,3,1,9]$, so that they can share the same LUT with symbol relabelling. Consequently, the first layer needs only three distinct LUTs. Thus the encoder can be constructed by a total of $3+3=6$ look-up tables. \endofproof\end{example}
\section{Conclusions}\label{secconclusions} 
A systematic code construction methodology has been presented for efficiently mapping binary source data to $q$-ary codewords with prescribed composition. The proposed framework is based on a decomposition of codewords into fixed-length subwords and a corresponding weight-matrix formulation that enables flexible and structured code design. A key advantage of the proposed approach is that encoding can be implemented with a small number of look-up tables (LUTs). 

The framework further supports multi-layer constrained coding, allowing an additional layer of encoding that improves throughput while preserving low implementation complexity. Analytical expressions for throughput and redundancy have been derived, providing insight into the trade-offs between efficiency and complexity. 

We have presented worked examples of binary-to-quaternary constant-composition codes of lengths ($n=180$) and ($n=2520$), respectively. By exploiting permutations among the subword weight vectors, the first-layer encoders can share LUTs, resulting in implementations with three and six distinct LUTs, respectively. Both constructions achieve an overall efficiency of approximately 82\%.

\end{document}